\documentclass[aps,prl,superscriptaddress,twocolumn]{revtex4-2}
\usepackage{amssymb}
\usepackage{graphicx}
\usepackage{dcolumn}
\usepackage{bm}
\usepackage{amsmath}
\usepackage[normalem]{ulem}
\usepackage{textcomp}
\usepackage{float}

\usepackage{xcolor}
\usepackage[normalem]{ulem}
\usepackage{placeins}

\usepackage{placeins}
\usepackage[unicode=true,bookmarks=true,bookmarksnumbered=false,bookmarksopen=false,breaklinks=false,pdfborder={0 0 1},backref=false,colorlinks=true]{hyperref}

\hypersetup{linkcolor=magenta,urlcolor=blue,citecolor=blue,pdfstartview={FitH},hyperfootnotes=false,unicode=true}
\def\be{\begin{equation}}
\def\ee{\end{equation}}
\def\bea{\begin{eqnarray}}
\def\eea{\end{eqnarray}}

\begin{document}
\title{Matter Thermalization Without Thermal Photon Statistics in a Cavity-Coupled Rydberg Atom Array}

\author{Xiaoen Han}
\affiliation{Department of Physics, National University of Defense Technology, Changsha 410073, P. R. China}

\author{Wang Huang}
\affiliation{Department of Physics, National University of Defense Technology, Changsha 410073, P. R. China}

\author{Rui Cao}
\affiliation{Department of Physics, National University of Defense Technology, Changsha 410073, P. R. China}

\author{Jianmin Yuan}
\affiliation{Institute of Atomic and Molecular Physics, Jilin University, Changchun 130012, P. R. China}
\affiliation{Department of Physics, National University of Defense Technology, Changsha 410073, P. R. China}

\author{Weibin Li}
\email{weibin.li@nottingham.ac.uk}
\affiliation{School of Physics and Astronomy, and Centre for the Mathematics
and Theoretical Physics of Quantum Non-equilibrium Systems,
University of Nottingham, Nottingham NG7 2RD, United Kingdom}

\author{Yongqiang Li}
\email{li\_yq@nudt.edu.cn}
\affiliation{Department of Physics, National University of Defense Technology, Changsha 410073, P. R. China}
\affiliation{Hunan Key Laboratory of Extreme Matter and Applications, National University of Defense Technology, Changsha 410073, P. R.  China}
\affiliation{Hunan Research Center of the Basic Discipline for Physical States, National University of Defense Technology, Changsha 410073,  P. R. China}

\begin{abstract}
Thermalization in interacting quantum many-body systems is commonly associated with equilibration across coupled degrees of freedom. 
Here we show that this expectation can fail in a cavity-coupled Rydberg atom array. Using matrix-product-state simulations, we identify a regime in which the atomic subspace exhibits conventional signatures of thermalization, including the relaxation of local observables and the growth of entanglement entropy.
The cavity field, however, develops noticeable nonthermal photon statistics, characterized by robust sub-Poissonian correlations and sizable number squeezing.
The nonclassical photon-statistics window lies between two nonergodic regimes, a nearly integrable one (Tavis-Cummings dynamics) and an ergodicity breaking one captured by a cavity-assisted PXP model.
The nonclassicality originates from many-body kinetic constraints that suppress Rydberg-excitation pairs and modify atom-cavity excitation exchange, yielding photon-number squeezing without requiring intrinsic photon-photon interactions.
Our results establish the cavity-coupled Rydberg atom array  as an experimentally accessible platform
for
tailoring photon statistics and probing novel thermalization dynamics.
\end{abstract}

\date{\today}

\maketitle

{\it Introduction.---}Understanding thermalization dynamics is a central challenge in quantum many-body physics~\cite{Deutsch1991,Srednicki1994,Rigol2008,RevModPhys.83.863,DAlessio2016,Deutsch_2018,ueda2020quantum}. Considerable progress has been made in studying many-body thermalization in various settings, including one-dimensional chains of ions~\cite{PhysRevLett.117.170401,Morong_2021,Schuckert2025}, superconducting circuits~\cite{PhysRevLett.127.020602,PhysRevLett.128.160502}, and atomic spins~\cite{Bernien_2017,Kim2018DetailedBalance,PhysRevX.15.011035}, and bosons made of atoms~\cite{Kaufman_2016,PhysRevX.8.021030} and photons~\cite{Schofield_2024}. These experiments have elucidated the relaxation of interacting many-body systems toward thermal equilibrium and revealed its breakdown due to mechanisms such as many-body localization~\cite{Schreiber_2015,Choi_2016,Nandkishore_2015,RevModPhys.91.021001}
and quantum many-body scars~\cite{Bernien_2017,Bluvstein_2021}. Despite this progress, research has predominantly focused on systems composed of a single type of constituent degrees of freedom. Hybrid cavity-Rydberg atom systems, combining many local atomic degrees of freedom with a few globally coupled photonic degrees of freedom,  provide a natural setting to explore how thermalization operates in systems with different types of coupled degrees of freedom.  In this setup, 
Rydberg interactions enable the control of strongly correlated atomic states through blockade constraints~\cite{Barredo_2016,endres2016atom,kim2016situ},
while collective light-matter coupling connects the atomic array to the cavity field, giving rise to a nontrivial interplay between the atomic and photonic sectors through dynamical feedback~\cite{PhysRevLett.128.083201,PhysRevLett.131.253603,PhysRevLett.130.173601,Shaw_2026,jgdt-d61y}.
The resulting dynamics can be probed through established quantum-optical measurements~\cite{Jia2018PolaritonicDot,Neuzner2016CavityInterference,PhysRevLett.129.203602,PhysRevA.105.043321,Dordevic2021,Grinkemeyer2025}. 
Existing studies in the closed system regime have focused on the many-body ground-state~\cite{PhysRevLett.110.090402,Gelhausen2016,z8gv-7yyk,m14q-xbzc}, long-range correlations~\cite{Puel2024MesonCavity, Bacciconi2025LocalVsNonlocal}, prethermalization~\cite{gqjz-tyqg}, and effective constraints of the Rydberg atom~\cite{586v-sxqr}. However, photon statistics have not been fully explored in various parameter regimes of the cavity-coupled Rydberg atom array. An emergent question here is whether thermalization of the local atomic subsystem necessarily extends to the globally coupled cavity field.

\begin{figure}[th!]
\includegraphics[trim = 0mm 0mm 0mm 0mm, clip=true, width=0.45\textwidth]{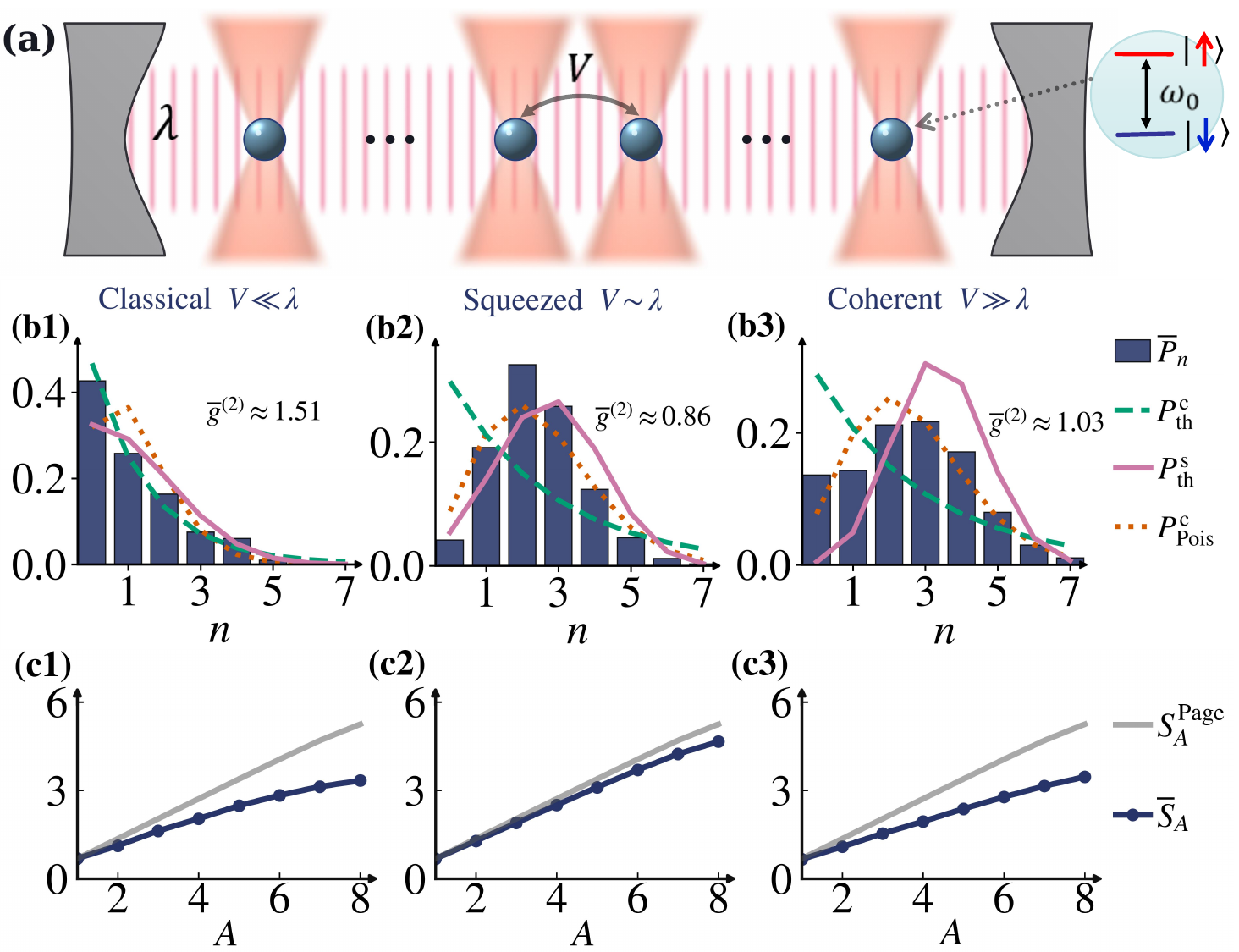}
\caption{(a) Schematic of the cavity-coupled Rydberg atom chain. A single cavity mode couples collectively to the atomic transition between the ground state $\left|\downarrow\right\rangle$ and the excited Rydberg state $\left|\uparrow\right\rangle$, with coupling strength $\lambda$ and transition frequency $\omega_0$. Rydberg atoms interact via nearest-neighbor van der Waals interactions of strength $V$.
(b1–b3) Photon statistics and (c1–c3) atomic entanglement entropy $\overline{S}_A$ at different \(V\). (b1,c1) For $V\ll\lambda$, the cavity field displays a coincidental thermal photon-number distribution $\overline{P}_n$ and super-Poissonian statistics $\overline{g}^{(2)}>1$, while $\overline{S}_A$ deviates from the corresponding Page values.  (b2,c2) At $V\sim\lambda$, the cavity subsystem exhibits a number-squeezed $\overline{P}_n$ and sub-Poissonian statistics $\overline g^{(2)}<1$, while $\overline{S}_A$ closely follows the Page values with atomic subsystem size $A$, indicating thermalization of atomic subsystem. %
(b3,c3) For $V\gg\lambda$, long-lived quantum many-body scar dynamics coexist with a Poissonian \(\overline{P}_n\) and Poissonian statistics \(\overline{g}^{(2)}\approx 1\).
Dashed and dotted curves denote the thermal and Poissonian distributions of an isolated cavity field, respectively, while the pink solid curve denotes the reduced thermal one of the coupled cavity-Rydberg atom system. Gray solid lines denote the Page values of the atomic subsystem. %
The array length is $L=16$, with (b1,c1) $V =0.1$, (b2,c2) $5$, and (b3,c3) $60$. See text for details.}
\label{figure-1}
\end{figure}

In this work, we address this question by exploiting the interplay between photon 
and matter sectors in a closed cavity-atom system, where a single cavity mode is globally coupled to an interacting Rydberg atom chain [Fig.~\ref{figure-1}(a)].
Using large-scale matrix-product-state (MPS) simulations~\cite{Schollwoeck2011,Haegeman2011} that fully capture quantum fluctuations of both matter and light~\cite{Bacciconi2025LocalVsNonlocal,YangWhite2020,Bacciconi2023,Ho2019},
we investigate the dynamics of the system following a quench from an initial state with the atomic subsystem in the $\mathbb{Z}_2$ state and the cavity mode in the vacuum state. 
By tuning the Rydberg interaction strength across weak, intermediate, and strong regimes, the atomic subspace exhibits three distinct dynamical behaviors: nonthermal dynamics, thermalization, and quantum many-body scar dynamics, respectively.
The cavity field, however, does not simply mirror the atomic dynamics: the intermediate regime features nonthermal photon-number statistics characterized by number squeezing, whereas the photon statistics in the weak- and strong-interaction regimes exhibit an initial-state dependence that mirrors the
atomic sector [Fig.~\ref{figure-1}(b)-(c)].
We show that this squeezing originates from Rydberg-blockade-induced many-body kinetic constraints and emerges during thermalizing dynamics, rather than through nonlinear optical processes~\cite{slusher1985observation,loudon1987squeezed,Birnbaum2005,Ourjoumtsev2011,Peyronel2012} or tailored light-matter dynamics~\cite{Jin2024,Puel2024MesonCavity,xiao2026}.
In the strong interaction regime, we show that the dynamics of the coupled system is captured by a cavity dressed PXP model.
Our results reveal a separation between the dynamical behaviors of matter and photon degrees of freedom, establishing constrained quantum dynamics as a mechanism for generating nonclassical states of light in a hybrid cavity-Rydberg atom array.

{\it Model and method.---}We consider a  Rydberg atom chain of length $L$ placed in a single-mode quantum cavity of frequency
$\omega_c$.
Each atom has a ground state $\left|\downarrow\right\rangle$ and a Rydberg state $\left|\uparrow\right\rangle$, separated by the transition frequency $\omega_0$ [see Fig.~\ref{figure-1}(a)]. In the rotating-wave approximation, dynamics of the many-body system is given by the Hamiltonian ($\hbar\equiv 1$),
\begin{eqnarray}
H&=& \delta\omega_0\sum_{i=1}^{L}\sigma_i^z +\delta\omega_c a^{\dagger}a+V\sum_{i=1}^{L-1}n_i n_{i+1}\nonumber \\
&+&\sum_{i=1}^{L} \lambda \left(a\sigma_i^{\dagger} + a^{\dagger}\sigma_i\right),
\label{equation-1}
\end{eqnarray}
where $\delta\omega_0$ and $\delta\omega_c$ denote the atomic and cavity detunings, respectively,
$V$ denotes the van der Waals interaction truncated to the nearest neighbor, and $\lambda$ denotes the atom-cavity coupling strength. 
$a$ ($a^{\dagger}$) is the annihilation (creation) operator for the cavity mode, $\sigma_i^{z}$ is the Pauli operator for the $i$th atom, and $\sigma_i^{\dagger} = \left|\uparrow_i\right\rangle \left\langle\downarrow_i\right|$ and $\sigma_i$ = $\left|\downarrow_i\right\rangle \left\langle\uparrow_i\right|$
are the atomic raising and lowering operators, respectively.  $n_i \equiv (1+\sigma_i^z)/2$ denotes the excited-state occupation. %
Throughout this work, we scale energy with respect to $\lambda$ and consider the resonant condition $\delta \omega_c = \delta \omega_0 = 0$. %

\begin{figure*}
\includegraphics[trim = 0mm 0mm 0mm 0mm, clip=true, width=0.95\textwidth]{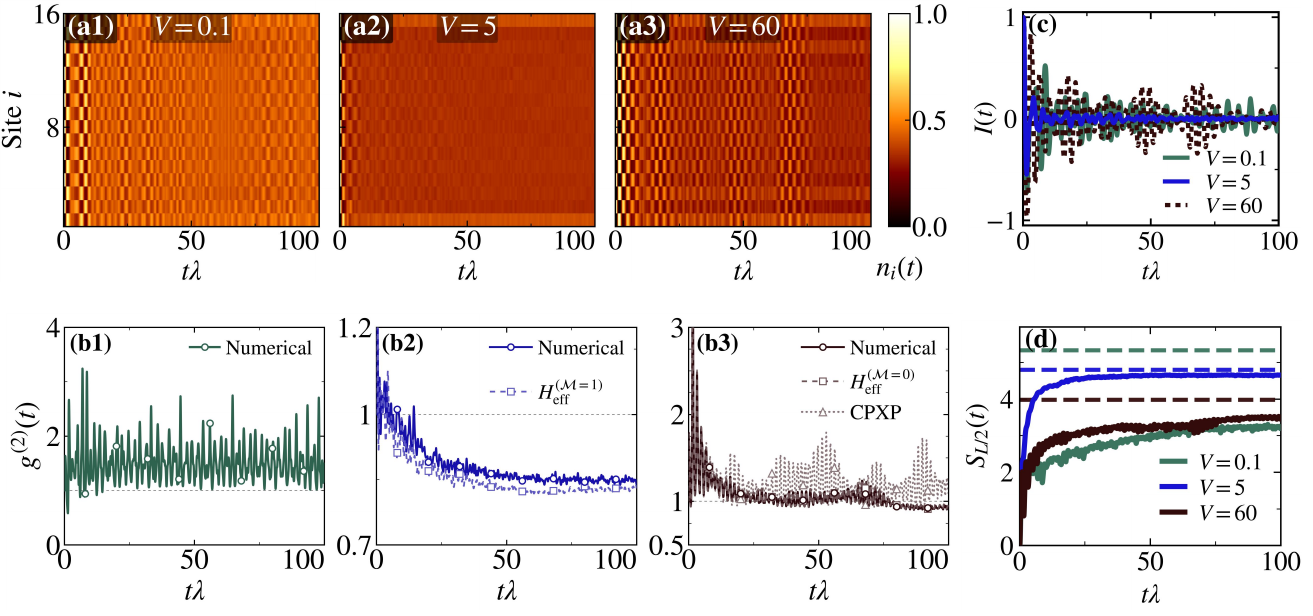}
\caption{Dynamics of the atom and photon sectors from TDVP simulations. 
(a1-a3) Time evolution of the Rydberg excitation density $n_i$. (a1) Weak interactions yield nonthermal atomic dynamics that retain memory of the initial state. (a2) Intermediate interactions lead to thermalization, with $n_i$ relaxing to its thermal value. (a3) Strong interactions give rise to long-lived, weakly damped oscillations characteristic of quantum many-body scars.
(b1-b3) Time evolution of second-order photon correlation $g^{(2)}(t)$ in the three dynamical regimes. (b1) In the nonthermal atomic regime, the cavity field exhibits photon bunching, $\overline{g}^{(2)}\approx 1.51$. (b2) In the thermalizing atomic regime, the photon statistics become sub-Poissonian, $\overline{g}^{(2)}\approx 0.86$. (b3) In the scarred regime, the cavity field displays nearly coherent photon statistics, $\overline{g}^{(2)}\approx1$. Dashed and dotted lines represent the results from the effective models in Eqs.~(2) and (3), respectively.
(c) Atomic density imbalance $I(t)$ and (d) half-chain entanglement entropy $S_{L/2}(t)$, where dashed lines denote the corresponding thermal ensemble predictions at the initial-state energy. We choose $L=16$, bond dimension 800~\cite{SM}, and $V=0.1$, $5$, and $60$, respectively.
}
\label{figure-2}
\end{figure*}

The Hamiltonian in Eq.~(\ref{equation-1}) admits two limiting cases.  When $\lambda=0$, the Hamiltonian of the atomic subspace reduces to a classical Ising model. In the limit $V=0$, the system is described by the integrable Tavis-Cummings model~\cite{Jaynes1963,Tavis1968}.
Away from these limits, the finite Rydberg interactions introduce blockade-induced kinetic constraints that restrict the accessible Hilbert space and modify properties of the coupled atom-cavity system~\cite{Puel2024MesonCavity, Bacciconi2025LocalVsNonlocal,gqjz-tyqg,586v-sxqr}. 
Here, we treat the cavity field and the atomic subsystem on an equal footing~\cite{Bacciconi2025LocalVsNonlocal,YangWhite2020,Bacciconi2023,Ho2019} and investigate their coupled nonequilibrium dynamics and the resulting photon statistics.

We consider quenches from far-from-equilibrium states, particularly the checkerboard state, $|\psi(0)\rangle = \left|\downarrow,\uparrow,\downarrow,\uparrow,\cdots\rangle\otimes|0\right\rangle$, which is a product state of the $\mathbb{Z}_2$ atomic state and the photon vacuum.
Such a state is experimentally accessible in state-of-the-art programmable optical-tweezer arrays coupled to high-finesse optical cavities~\cite{PhysRevLett.130.173601,PhysRevLett.131.253603}. 
The real-time dynamics is simulated using exact diagonalization (ED) for small systems~\cite{Phillip2017QuSpin} and the time-dependent variational principle (TDVP) within the MPS framework for larger ones~\cite{Haegeman2011,Haegeman2016}. Further numerical details are provided in the Supplemental Material (SM)~\cite{SM}.

{\it Dynamics of the atom and photon subspace.---}
By tuning the Rydberg interaction $V$, we identify three dynamical regimes in which atomic 
dynamics and cavity photon statistics exhibit distinct behaviors, as summarized in Fig.~\ref{figure-2}.
In the weak-interaction regime $V \ll \lambda$, the atomic subspace exhibits incomplete relaxation over the time window considered, as reflected in the persistent oscillations of the local Rydberg excitation density $n_i(t)$ [Fig.~\ref{figure-2}(a1)] and atomic density imbalance $I(t)={\sum_{i=1}^{L}(-1)^i  n_i(t)}/{\sum_{i=1}^{L}(-1)^in_i(0)}$ [Fig.~\ref{figure-2}(c)], together with the saturation of the half-chain entanglement entropy $S_{L/2}(t)$ below its thermal value [Fig.~\ref{figure-2}(d)]. 
These features are consistent with the nearly integrable Tavis-Cummings dynamics governing this regime~\cite{Tavis1968,Jarvis_2009,PhysRevA.79.053825,PhysRevA.109.033716}.
The atomic backaction on the cavity field is expected to give rise to initial-state-dependent photon statistics~\cite{SM,tiwari2023study,PhysRevA.109.033716,tavis2026,marinelli2025}. For the $\mathbb{Z}_2$ initial state considered here, the time-averaged equal-time second-order photon correlation $\overline{g}^{(2)}\approx1.51$ indicates photon bunching [Fig.~\ref{figure-2}(b1)], while the time-averaged photon-number distribution $\overline{P}_n$ closely follows a coincidental thermal distribution of an isolated single-mode cavity field at the same mean photon number [Fig.~\ref{figure-1}(b1)]. Details of the time averaging are provided in SM~\cite{SM}.

As the interaction strength increases to the intermediate regime $V \sim \lambda$, the system moves away from the integrable Tavis-Cummings limit, and the atomic sector exhibits thermalizing dynamics over the simulated timescale.
Indeed, the atomic sector exhibits clear thermalizing signatures: $n_i(t)$ rapidly relaxes [Fig.~\ref{figure-2}(a2)], $I(t)$ approaches its thermal ensemble value [Fig.~\ref{figure-2}(c)], and $S_{L/2}(t)$ grows toward its thermal plateau [Fig.~\ref{figure-2}(d)].
Standard intuition suggests that such a scrambled atomic bath should drive the single-mode cavity field toward either thermal or Poissonian photon statistics.
Instead, the cavity field develops sizable nonclassical photon statistics, characterized by sub-Poissonian correlations $\overline{g}^{(2)}\approx 0.86$ [Fig.~\ref{figure-2}(b2)] and a narrowed $\overline{P}_n$ [Fig.~\ref{figure-1}(b2)].
The numerical stability of these results is checked by comparing calculations with different bond dimensions~\cite{SM}. We further perform ED simulations for $L=14$, which confirm the robustness of nonthermal photon statistics up to $t\lambda=1000$~\cite{SM}.
Finally, we examine the dynamics from other initial states with the same energy as the $\mathbb{Z}_2$ state and find that the coexistence of atomic thermalization and nonclassical photon statistics persists (see SM~\cite{SM}).

Upon entering the strong Rydberg blockade regime $V \gg \lambda$, the dynamics cross over from thermalization to a quantum many-body scar regime.
The large energy cost of adjacent Rydberg excitations suppresses transitions out of the blockade subspace, leading to constrained dynamics with apparent, long-lived nonthermal revivals in $n_i(t)$ [Fig.~\ref{figure-2}(a3)] and oscillations in $I(t)$ [Fig.~\ref{figure-2}(c)].
As the atoms are predominantly confined to this pair blockade subspace, their back-action on the cavity field becomes more structured. 
For the initial state considered here, $\overline{g}^{(2)}$ approaches the Poissonian limit of unity, and $\overline {P}_n$ exhibits a coherent-state-like photon-number distribution, consistent with that of a bare cavity mode at the same mean photon number [Fig.~\ref{figure-1}(b3)].

{{\it Nonthermal photon statistics due to many-body kinetic constraint---}} 
To elucidate the photon statistics observed in the preceding section, we derive effective descriptions in different regimes. In the limit of vanishing Rydberg interactions, the atom-cavity Hamiltonian reduces to the exactly solvable Tavis-Cummings model, $H_{\mathrm{TC}}=\lambda(aJ_++a^\dagger J_-)$, where $J_\pm=\sum_{i=1}^{L}\sigma_i^\pm$. By exploiting the conservation of total spin and total excitation number, we obtain an exact expression for $g^{(2)}(t)$ (see SM~\cite{SM}).
The resulting analytical prediction agrees with the full
atom-cavity dynamics in the weakly interacting
limit, yielding $\overline{g}^{(2)}\to 2.0326$ in the
thermodynamic limit, reminiscent of thermal photon statistics (see Fig.~S6~\cite{SM}).

When the Rydberg interaction dominates, $V > \lambda$, the blockade constraint restricts the accessible atomic configurations. 
To investigate how this constraint shapes the photon statistics, we construct a second-order Schrieffer-Wolff effective Hamiltonian within the retained subspace $\mathcal P=\bigoplus_{m=0}^{\mathcal M}\mathcal H_m$, while perturbatively accounting for the complementary subspace
$\mathcal Q=\bigoplus_{m>\mathcal{M}}\mathcal H_m$. 
Here, $\mathcal M$ denotes the cutoff in the number of adjacent Rydberg pairs, and $\mathcal H_m$ is the subspace with exactly
$m$ such pairs.
Defining
$\mathcal{X}_{mm'}=P_mXP_{m'}$, where
$X\equiv\lambda\sum_i(a\sigma_i^++a^\dagger\sigma_i^-)$ and $P_m$ denotes the projector onto $\mathcal H_m$, we obtain an effective constrained Hamiltonian, 
\begin{align}
H_{\mathrm{eff}}^{(\mathcal{M})}
&={}V\sum_{m=0}^{\mathcal M}mP_m
+\sum_{m,m'=0}^{\mathcal{M}}\mathcal{X}_{mm'}
\label{eq:sw2_B01_main}\\
&-\frac{1}{2V}
\sum_{\substack{0\leq m,m'\leq\mathcal M\\q>\mathcal M}}
\left(\frac{1}{q-m}+\frac{1}{q-m'}\right)
\mathcal X_{mq}\mathcal X_{qm'},
\nonumber
\end{align}
where the first term represents the unperturbed interaction energy in the retained subspace. The second term describes the first-order coupling within the retained subspace, while the third accounts for second-order virtual transitions through the eliminated high-energy sectors. Details of the derivation are provided in SM~\cite{SM}.

\begin{figure}[t]
\includegraphics[trim = 0mm 0mm 0mm 0mm, clip=true, width=0.485\textwidth]{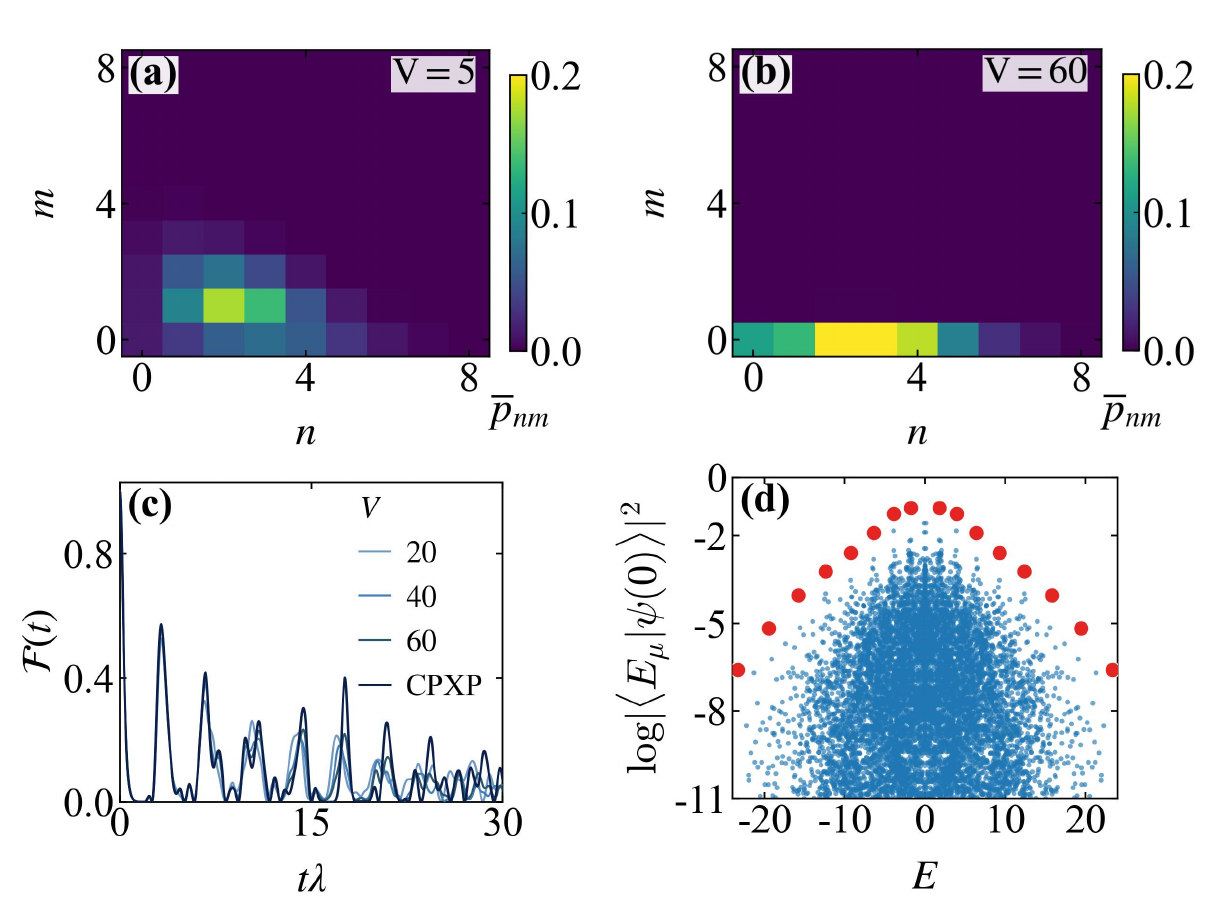}
\caption{Origin of the nonclassical cavity state and emergence of the scar regime. 
(a,b) Time-averaged joint probability distributions $\overline{p}_{nm}$ of the photon number $n$ and adjacent Rydberg-pair number $m$ for (a) $V=5$, and (b) $V=60$, respectively. In the intermediate interaction regime, the one-pair Rydberg sector dominates, constraining the photon-number distribution through conservation of the total atom-cavity excitation number.
(c) Time evolution of the fidelity $\mathcal{F}(t)$ for different interaction strengths, compared with the results of the effective CPXP model. The agreement demonstrates that the CPXP model captures the revival dynamics in the strong-interaction regime.
(d) Distribution of the initial-state overlaps with the eigenstates of the CPXP model.
Red and blue dots denote eigenstates with relatively large overlap weights and the remaining eigenstates, respectively. The former form a scar-like structure. We choose $L=16$.}

\label{figure-3}
\end{figure}

To identify the relevant pair sectors in the intermediate-interaction regime, we examine the joint photon- and pair-number distribution $p_{nm}(t)=\langle\psi(t)|(P_m\otimes |n\rangle\langle n|)|\psi(t)\rangle$.
Its long-time average $\overline{p}_{nm}$ reveals the participation of different pair sectors. 
As shown in Fig.~\ref{figure-3}(a), the dominant population resides in the \(m\leq1\) sectors for $V=5$, highlighting the role of finite blockade effects.
To examine this effective description, we compare the dynamics of $g^{(2)}(t)$ predicted by $H_{\mathrm{eff}}^{(\mathcal M=1)}$ with those obtained from the full Hamiltonian in Eq.~(\ref{equation-1}). As shown in Fig.~\ref{figure-2}(b2), the two agree remarkably well, demonstrating that the emergent nonthermal photon statistics originate from the interplay between blockade-induced many-body constraints and atom-cavity excitation exchange coupling.

In the strong-interaction regime $V\gg \lambda$, the Rydberg blockade suppresses configurations with adjacent Rydberg excitations. This yields a cavity-assisted PXP (CPXP) model~\cite{SM},
\begin{eqnarray}
H_{\rm CPXP}=&\sum_i\lambda\left(ap_{i-1}\sigma_i^+p_{i+1}+
{\rm H.c.}
\right),
\label{CPXP}
\end{eqnarray}
where
$p_i=\left|\downarrow_i\right\rangle\left\langle \downarrow_i\right|=1-n_i$.
Compared to the PXP model~\cite{Turner2018NaturePhys,PhysRevB.98.155134,Turner2018NaturePhys,PhysRevLett.122.173401,PhysRevLett.122.220603,PhysRevB.105.125123,PhysRevLett.126.103002,Giudici2024FloquetPXP,Kerschbaumer2025BeyondPXP}, the constraint of the atomic excitation is accompanied by the photon state.
As shown in Fig.~\ref{figure-3}(b), the joint Rydberg-pair probability at $V=60$ is predominantly concentrated in the $m=0$ sector, i.e. there is no pair excitation. 
The effective models in Eq.~(2) with $\mathcal M=0$ and Eq.~(\ref{CPXP}) capture the full dynamics well, as shown in Fig.~\ref{figure-2}(b3).
Fig.~\ref{figure-3}(c) 
compares the fidelity $\mathcal{F}(t)=|\langle\psi(0)|\psi(t)\rangle|^2$
of the full Hamiltonian with that of the effective CPXP model. The main revival peaks agree remarkably well, and the fidelities for different $V$ nearly overlap, indicating that the effective description captures the revival dynamics in the strong-interaction regime. To elucidate their spectral origin, we examine the overlap weights of the initial state with the eigenstates of the CPXP model, 
$w_\mu=|\langle E_\mu|\psi(0)\rangle|^2$, with $E_\mu$ denoting its eigenvalues. As shown in Fig.~\ref{figure-3}(d), the weights are concentrated on a sparse subset of eigenstates, forming a tower-like structure reminiscent of quantum many-body scars~\cite{Turner2018NaturePhys,Moudgalya2022Review,Serbyn_2021}. Since the fidelity can be written as $\mathcal F(t)=|\sum_\mu w_\mu e^{-iE_\mu t}|^2$, the approximately regular energy spacing of these high-weight eigenstates leads to the rephasing of their dynamical phases at specific times, giving rise to the observed revivals~\cite{Chandran2023Scars,Lerose2025LongRangeScars,Turner2018NaturePhys}.

\begin{figure}[t]
\includegraphics[trim = 0mm 0mm 0mm 0mm, clip=true, width=0.485\textwidth]{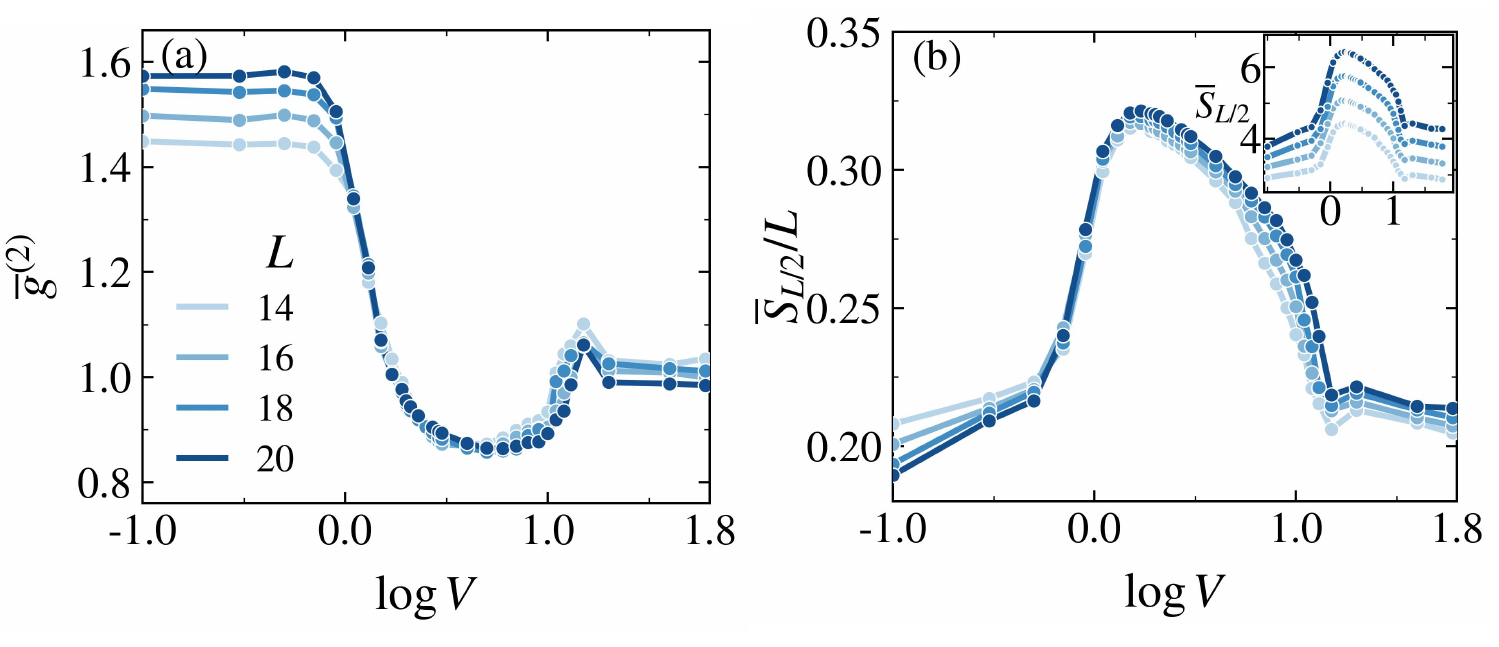}
 \caption{Interaction dependence and finite-size scaling. (a) $\overline{g}^{(2)}$ as a function of the Rydberg interaction strength $V$ for different system sizes. In the intermediate interaction regime, $\overline{g}^{(2)}$ remains below unity with weak system-size dependence, demonstrating the robustness of sub-Poissonian photon statistics. (b) Finite-size scaling of $\overline{S}_{L/2}$ as a function of $V$. In the intermediate interaction regime, the rescaled $\overline{S}_{L/2}/L$ approximately collapses onto a common curve, consistent with volume-law entanglement scaling, whereas no such collapse is observed in the weak- and strong-interaction regimes.
 The inset shows the unscaled $\overline{S}_{L/2}$ for different system sizes.}
\label{figure-4}
\end{figure}

{\it Parameter dependence and finite-size scaling.---}To assess the robustness of the coexistence of atomic thermalization and nonthermal photon statistics, we further examine $\overline{g}^{(2)}$ and the long-time-averaged half-chain entanglement entropy $\overline{S}_{L/2}$ over a range of $V$.
Fig.~\ref{figure-4}(a) shows the dependence of $\overline{g}^{(2)}$ on $V$ for different system sizes. In the intermediate interaction regime, $\overline{g}^{(2)}$ remains below unity, reaching a minimum of $0.86$. The profile is largely insensitive to the system size, demonstrating the robustness of the nonclassical photon statistics. 
By comparison, in the weak- and strong-interaction regimes, $\overline{g}^{(2)}$ approaches 2 and 1 with increasing system size, respectively, consistent with thermal and Poissonian photon statistics characteristic of a single-mode cavity field.
Fig.~\ref{figure-4}(b) presents the system-size scaling of $\overline{S}_{L/2}$ as a function of $V$. In the intermediate interaction regime, the rescaled $\overline{S}_{L/2}/L$ approximately collapses onto a common curve for different system sizes, indicating volume-law entanglement scaling and providing further evidence for thermalization of the atomic sector (see also subsystem-size scaling of entanglement in Fig.~\ref{figure-1}(c1-c3) and in Refs.~\cite{SM,gogolin2016equilibration,PhysRevLett.127.040603,PRXQuantum.3.030201}). Such a collapse is absent in both the weak- and strong-interaction regimes, consistent with the nonthermal dynamics of the atomic sector. %

{\it Conclusion and outlook.---}We have demonstrated an unexpected separation between atomic thermalization and photonic nonclassicality in a hybrid cavity-Rydberg system. The Rydberg array exhibits dynamical signatures consistent with thermalization, whereas the cavity field develops robust sub-Poissonian photon statistics and photon-number squeezing.
This squeezing originates from the suppression of adjacent Rydberg-excitation pairs by many-body kinetic constraints, which restricts the accessible atomic configurations and thereby narrows the photon-number distribution, without requiring intrinsic photon-photon interactions.
Our predictions can be explored using current cavity-QED and Rydberg-array experimental techniques~\cite{SM}.
These findings highlight the rich thermalization dynamics of hybrid quantum light-matter systems and the role of many-body kinetic constraints in shaping their nonequilibrium properties.
Several questions remain open,
including the long-time fate of this thermalization
separation in the thermodynamic limit and the effect of photon loss on the nonthermal photon statistics~\cite{Plenio1998,Gelhausen2016}. It will also be interesting to extend the study of hybrid matter-photon dynamics to two-dimensional cavity-Rydberg atom platforms
~\cite{gqjz-tyqg,Chen2023RydbergXY,GonzalezCuadra2025StringBreaking}
and to systems with engineered long-range interactions that give rise to Hilbert-space fragmentation
~\cite{PhysRevX.15.011035,PhysRevX.14.011025}.

\textit{Acknowledgments---} We acknowledge useful discussions with Yuqiang Liu, Hao Zhang and Gang Li. This work was supported by the National Natural Science Foundation of China (under Grants No. 12674337, No. 12374252, and No. 12074431), and the Science and Technology Innovation Program of Hunan Province under Grant No. 2024RC1046. Numerical calculations were performed on the TianHe-1A cluster of the National Supercomputer Center at Tianjin.

\bibliography{refs}

\clearpage
\onecolumngrid

\clearpage

\setcounter{figure}{0}

\renewcommand{\thefigure}{S\arabic{figure}}

\renewcommand{\theHfigure}{supp.\arabic{figure}}

\newcommand{\SMContentsSection}[2]{%
  \par\noindent\hyperref[#1]{#2}%
  \hfill\hyperref[#1]{\pageref*{#1}}%
  \par\vspace{0.24em}%
}

\newcommand{\SMContentsSubsection}[2]{%
  \par\noindent\hspace*{2em}\hyperref[#1]{#2}%
  \hfill\hyperref[#1]{\pageref*{#1}}%
  \par\vspace{0.08em}%
}

\begin{center}
  {\Large\bfseries Supplemental Material\par}
  \vspace{0.8em}
  {\bfseries CONTENTS\par}
\end{center}
\vspace{0.55em}

\begingroup
\small

\SMContentsSection{sec:s1}
  {S1. Numerical methods and convergence analysis}
\SMContentsSubsection{sec:(A)}
  {(A) Exact diagonalization and TDVP simulations}
\SMContentsSubsection{sec:(B)}
  {(B) Numerical convergence tests}
  
\SMContentsSection{sec:s2}
  {S2. Subsystem-size dependence of entanglement entropy}
\SMContentsSection{sec:s3}
  {S3. Initial-state dependence of many-body dynamics}

\SMContentsSection{sec:s4}
  {S4. Photon correlations in the exact Tavis-Cummings model}

\SMContentsSection{sec:s5}
  {S5. Effective model in the Rydberg blockade regime}
\SMContentsSubsection{sm:(A)}
  {(A) Model and perturbative approach}
\SMContentsSubsection{sm:(B)}
  {(B) Effective Hamiltonian in the moderate-interaction regime}
\SMContentsSubsection{sm:(C)}
  {(C) Effective Hamiltonian in the strong-blockade regime}

\SMContentsSection{sec:s6}
  {S6. Experimental realization and detection}

\endgroup
\vspace{1.1em}

This Supplemental Material presents the numerical methods and convergence tests (Sec. S1), subsystem-size dependence of the entanglement entropy (Sec. S2), initial-state dependence (Sec. S3), the Tavis-Cummings analysis (Sec. S4), effective Hamiltonians in the Rydberg blockade regime (Sec. S5), and the experimental parameters for probing the proposed dynamics (Sec. S6).

\section*{S1. Numerical methods and convergence analysis}
\phantomsection\label{sec:s1}
\subsection*{A. Exact diagonalization and TDVP simulations}
\phantomsection\label{sec:(A)}
In this section, we provide the numerical details of our approach. To fully account for quantum fluctuations in both subspaces, we treat the atomic and photonic degrees of freedom on an equal footing. Specifically, we simulate the unitary dynamics governed by Eq. (1) of the main text, starting from a general initial state
\begin{equation}
|\psi(0)\rangle=|\psi_{\mathrm{at}}(0)\rangle\otimes|\psi_{\mathrm{ph}}(0)\rangle,
\end{equation}
where $|\psi_{\mathrm{at}}(0)\rangle$ and $|\psi_{\mathrm{ph}}(0)\rangle$ denote the initial atomic and photonic states, respectively.
In our numerical calculations, the cavity mode is included as an additional site at one end of the chain, with the $L$ two-level atoms occupying the remaining sites.
The cavity mode is represented in a truncated Fock basis $\{|0\rangle,|1\rangle,\ldots,|n_{\max}\rangle\}$, where $n_{\max}$ denotes the maximum retained photon number. 

For larger systems, we represent the many-body wavefunction using matrix product states (MPS)~\cite{Schollwoeck2011,Cirac2021}. The full atom-cavity Hamiltonian is encoded as a matrix-product operator (MPO)~\cite{Schollwoeck2011,Hubig2017MPO}, and the real-time dynamics is simulated using the two-site time-dependent variational principle (TDVP)~\cite{Haegeman2016,Goto2019TDVP,Paeckel2019TDVP}. The TDVP simulations are implemented using the ITensor library~\cite{Matthew2022The}. The numerical accuracy is controlled by the time step $\Delta t$, the maximum MPS bond dimension $\chi_{\max}$, and the singular-value truncation cutoff. %
For small systems, we independently compute the full wavefunction dynamics using exact diagonalization (ED) with the QuSpin package~\cite{Phillip2017QuSpin}. Both approaches preserve the total excitation number, $\mathcal{N}=a^\dagger a+\sum_i n_i$. %

\begin{figure}[htbp!]
    \centering
    \includegraphics[width=0.8\linewidth]
    {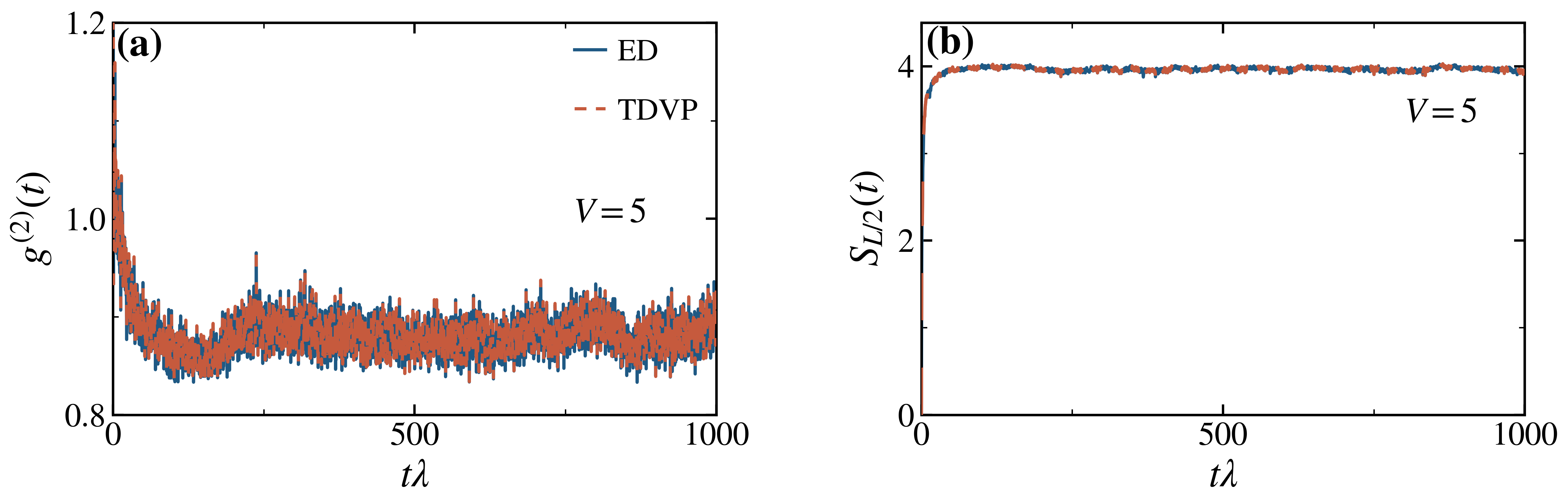}
    \caption{Comparison between ED and TDVP results. Time evolution of (a) the equal-time second-order photon correlation $g^{(2)}(t)$, and (b) the half-chain  entanglement entropy $S_{L/2}(t)$ for Rydberg interaction strength $V=5$. The two methods show excellent agreement. All calculations are performed for $L=14$.}
    \label{fig:s1a_ed_mps}
\end{figure}

To benchmark TDVP against ED, we compare the time evolution of the equal-time second-order photon correlation $g^{(2)}(t)$ and the half-chain entanglement entropy $S_{L/2}(t)$, as shown in Fig.~\ref{fig:s1a_ed_mps}.
The comparison is performed at $V=5$, corresponding to the intermediate-interaction regime.
We use the $\mathbb{Z}_2$ atomic configuration with the cavity in vacuum as the initial state, $|\psi(0)\rangle = \left|\downarrow,\uparrow,\downarrow,\uparrow,\cdots\rangle\otimes|0\right\rangle$. The ED and TDVP results agree well for both observables over the entire time evolution, confirming the reliability of the TDVP simulations. Both methods employ identical Hamiltonian parameters, initial states, and photon cutoffs.

\begin{figure}[th]
\centering
\includegraphics[width=0.8\textwidth]
{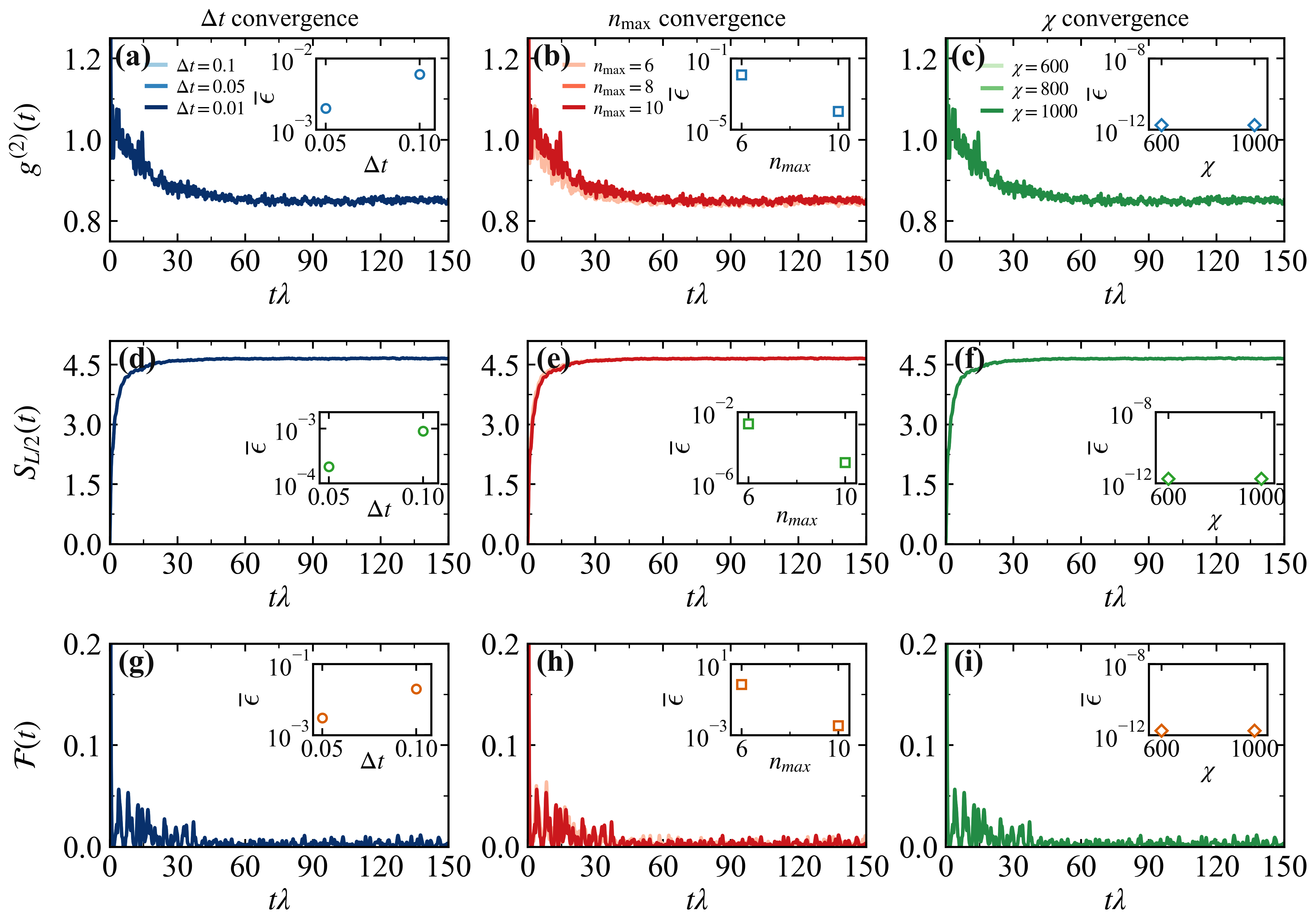}
\caption{Numerical convergence of the TDVP simulations. Time evolution of (a-c) the equal-time second-order photon correlation $g^{(2)}(t)$, (d-f) the half-chain entanglement entropy $S_{L/2}(t)$, and (g-i) the fidelity $\mathcal{F}(t)$ for $L=16$ and $V=5$. The left, middle, and right columns show the convergence with respect to the time step $\Delta t=0.1, 0.05, 0.01$, the cavity Fock-space cutoff $n_{\max}=6, 8, 10$, and the maximum MPS bond dimension $\chi_{\max}=600, 800, 1000$, respectively. The insets show the relative deviation $\overline\epsilon$ of each observable from its corresponding reference result, evaluated over $100\leq t\lambda \leq150$. The reference parameters are $\Delta t_{\rm ref}=0.01$, $n_{\max}^{\rm ref}=8$, and $\chi_{\max}^{\rm ref}=800$ for the left, middle, and right columns, respectively.}

\label{fig:S3_convergence}
\end{figure}
\begin{figure}[th]
\centering
\includegraphics[width=0.8\linewidth]{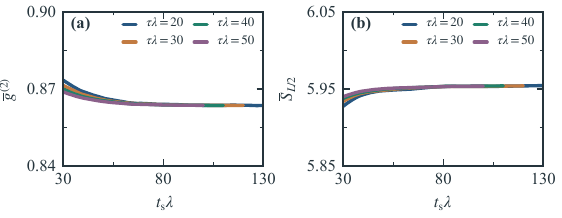}
\caption{Robustness of time-averaged observables against the choice of averaging window. Sliding-window averages of (a) the second-order photon correlation
$\overline{g}^{(2)}$ and (b) the half-chain entanglement entropy
$\overline{S}_{L/2}$, plotted as functions of the averaging-window starting time
$t_s$. The calculations are performed for $L=20$ and $V=5$.}
\label{fig:sm-window-average}
\end{figure}

\subsection*{B. Numerical convergence tests}
\phantomsection\label{sec:(B)}

In this section, we assess the numerical convergence of the TDVP method. As a representative example, we consider a system with \(L=16\), and systematically investigate the convergence with respect to the time step $\Delta t$, the cavity Fock-space cutoff $n_{\max}$, and the maximum MPS bond dimension $\chi_{\max}$. We monitor the convergence using three quantities: the equal-time second-order photon correlation
\begin{equation}
g^{(2)}(t)=
\frac{\langle a^\dagger a^\dagger aa\rangle_t}
{\langle a^\dagger a\rangle_t^2},
\end{equation}
the von Neumann entanglement entropy 
\begin{equation}
S_{A}(t)
=-\mathrm{Tr}\left[\rho_A(t)\ln\rho_A(t)\right],
\end{equation} and the fidelity 
\begin{equation}
\mathcal{F}(t)=|\langle\psi(0)|\psi(t)\rangle|^2.
\end{equation}
Here, $\rho_A(t)=\mathrm{Tr}_{\bar A}[\rho(t)]$ denotes the reduced density matrix, where $A$ consists of the first few atomic sites and $\bar A$ includes all remaining atomic sites and the cavity mode. To quantify the numerical convergence, we calculate the relative deviation
\begin{equation}
\epsilon(t)
=\sqrt{
\frac{
[O_h(t)-O_{\rm ref}(t)]^2}
{ O_{\rm ref}^2(t)
}
},
\end{equation}
where $h$ denotes the numerical parameter being varied, namely $\Delta t$, $n_{\max}$, or $\chi_{\max}$, and $O_h(t)$ is the corresponding observable obtained with that parameter. $O_{\rm ref}(t)$ denotes the reference result. We further define $\overline{\epsilon}$ as the time average of $\epsilon(t)$ over the time window considered. %

In Figs.~\ref{fig:S3_convergence}(a), (d), and (g), we examine the dependence of $g^{(2)}(t)$, $S_{L/2}(t)$, and $\mathcal{F}(t)$, respectively, on the time step $\Delta t$.
We find that $\Delta t=0.01$ provides sufficient accuracy for the simulations considered here. Figs.~\ref{fig:S3_convergence}(b), (e), and (h) show the convergence with respect to the photon Fock-space cutoff $n_{\max}$, indicating that $n_{\max}=8$ is sufficient. Finally, Figs.~\ref{fig:S3_convergence}(c), (f), and (i) demonstrate convergence with increasing bond dimension, with $\chi_{\max}=800$ yielding sufficiently accurate results. Based on these convergence tests, we use $\Delta t=0.01$ and $\chi_{\max}=800$ in our two-site TDVP simulations. For $L=16$, we set $n_{\max}=L/2=8$, which covers the entire photon-number sector accessible from the $\mathbb{Z}_2$ initial state under total excitation-number conservation.

In addition, we examine the robustness of the time-averaged second-order photon correlation,
\begin{equation}
\overline{g}^{(2)}=\frac{1}{\tau}\int_{t_s}^{t_s+\tau}g^{(2)}(t)\,dt,
\end{equation}
and the time-averaged half-chain entanglement entropy,
\begin{equation}
\overline{S}_{L/2}=\frac{1}{\tau}\int_{t_s}^{t_s+\tau}S_{L/2}(t)\,dt,
\end{equation}
against the choice of averaging interval $\tau$. As a representative example, we consider a system with $L=20$ and $V=5$.
As shown in Fig.~\ref{fig:sm-window-average}, we plot these time-averaged observables as functions of the starting time $t_s$ using different averaging-window durations $\tau\lambda=20,30,40,$ and $50$.  
The time averages obtained with different $\tau$ become increasingly consistent as $t_s$ increases. At late times, the averages become nearly insensitive to both the starting time and the averaging-window duration. 
Throughout the main text, we therefore calculate the time averages over the interval $t\lambda\in[100,150]$.

\section*{S2. Subsystem-size dependence of entanglement entropy}\label{sec:s2}
\begin{figure}[thbp!]
\centering
\includegraphics[width=0.5\textwidth]{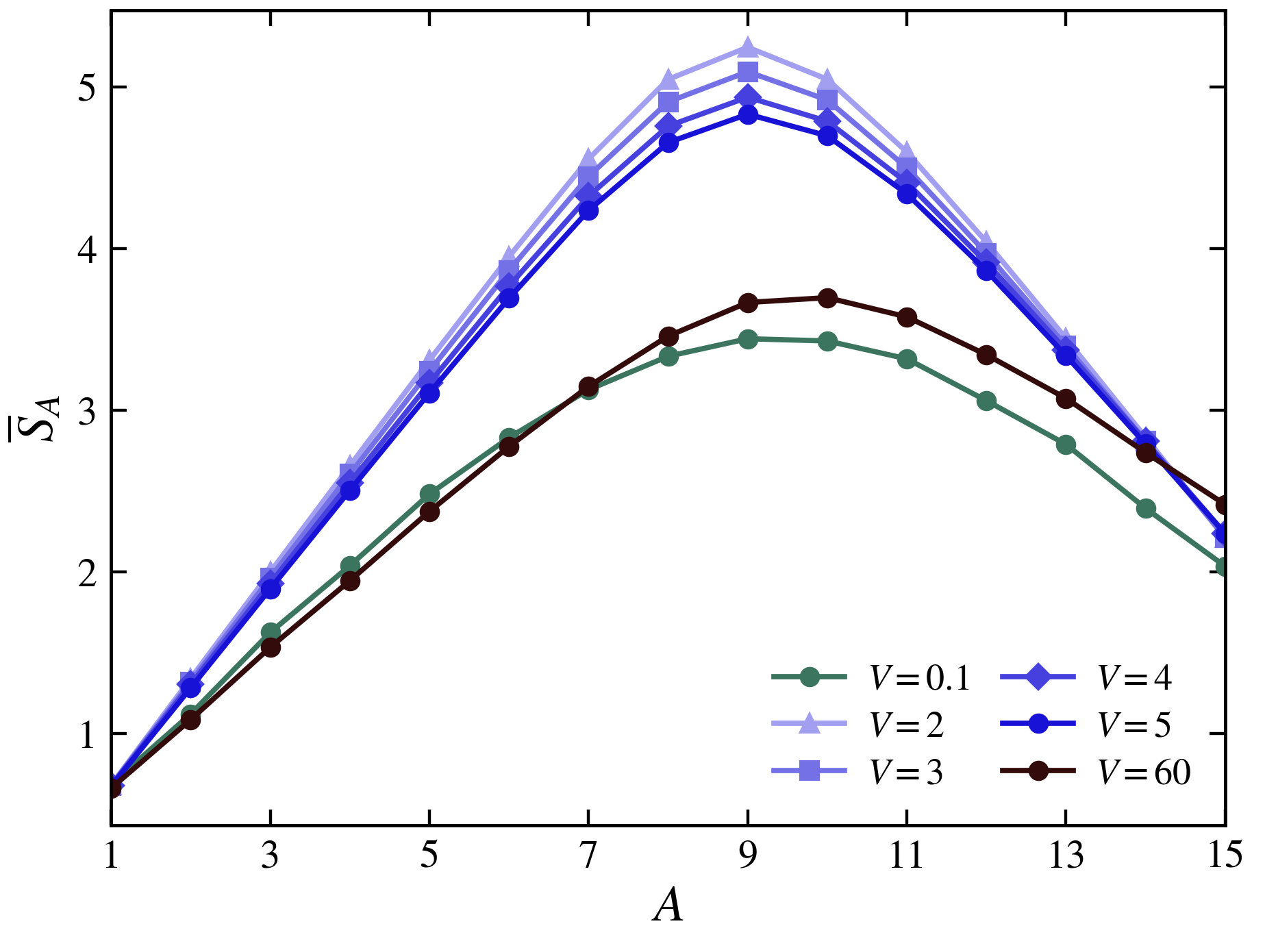}
\caption{Subsystem-size dependence of the long-time-averaged atomic von Neumann entropy $\overline{S}_A$ for $L=16$ and various interaction strengths. At small subsystem sizes, the entropy exhibits approximately linear scaling with subsystem size in the intermediate-interaction regime, consistent with thermalization of the atomic subsystem, whereas no such linear scaling is observed in the weak- and strong-interaction regimes.}
\label{fig:S6}
\end{figure}

Entanglement entropy provides an important measure of quantum
correlations in many-body systems, and its scaling with
subsystem size reveals the underlying entanglement
structure~\cite{Amico2008,Eisert2010}.
Its dynamical evolution and spatial scaling also provide
useful signatures of quantum thermalization~\cite{DAlessio2016,Kaufman_2016}.
In this section, we examine the corresponding spatial dependence using the
von Neumann entropy employed in the main text.

Figure~\ref{fig:S6} shows the long-time-averaged atomic von Neumann entropy $\overline{S}_A$ as a function of
subsystem size $A$ for $L=16$. In the intermediate-interaction regime, the entropy increases approximately linearly with $A$ for $A< L/2$, indicating volume-law scaling. By contrast, the entropy does not exhibit a comparable linear dependence on $A$ in the weak- and strong-interaction regimes. This volume-law scaling, together with the relaxation of local observables and the agreement of the half-chain entropy with its thermal value, supports thermalization of the atomic subsystem in the intermediate-interaction regime. The full spatial entropy profile is asymmetric about the atomic half-chain because the cavity mode is treated as an additional site in the subsystem partition. Nevertheless, the entropies of complementary subsystems remain equal, as the combined atom--cavity system remains in a pure state under unitary evolution~\cite{Amico2008,ArakiLieb1970}.

\section*{S3. Initial-state dependence of many-body dynamics}\label{sec:s3}
\begin{figure}[htbp!]
\centering
\includegraphics[width=\linewidth]
{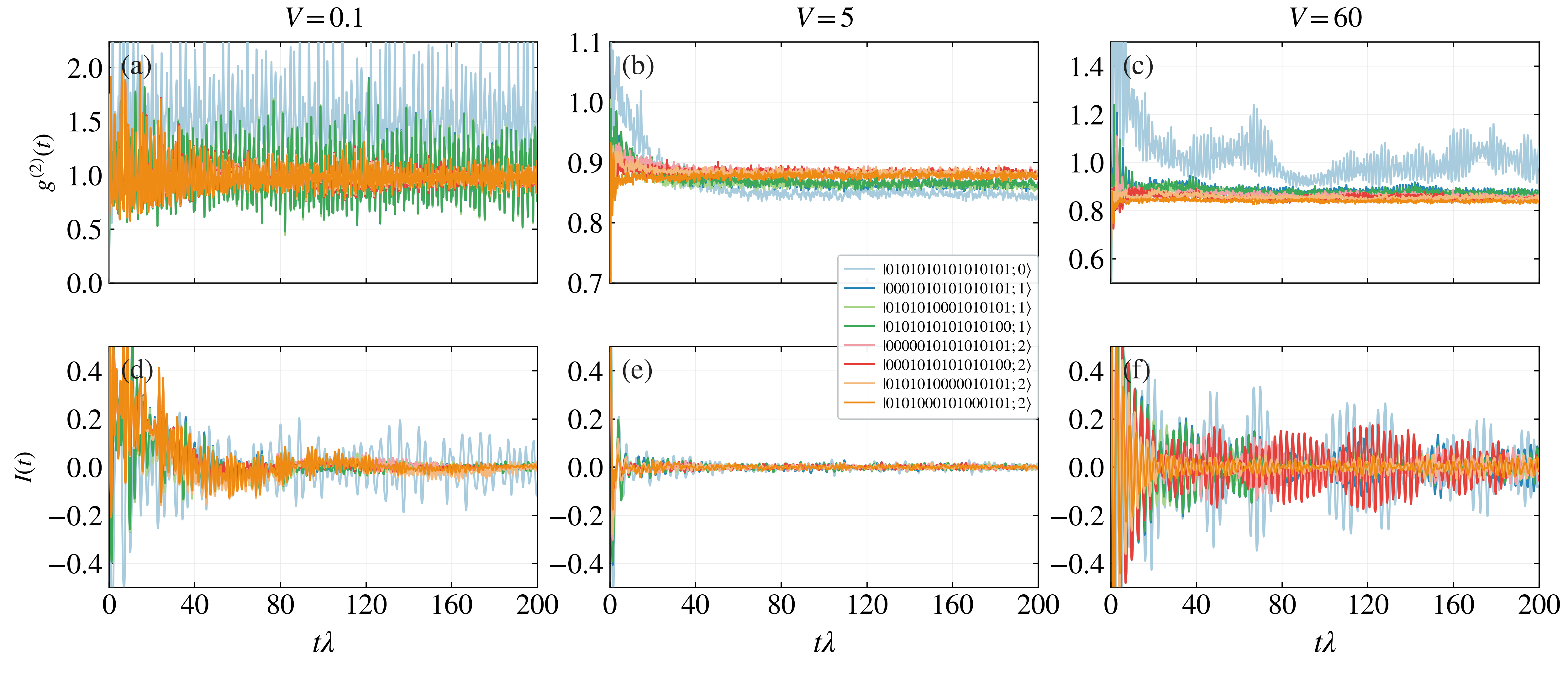}
\caption{Initial-state dependence of the atom-cavity dynamics. (a-c) Time evolution of the second-order photon correlation $g^{(2)}(t)$ for interaction strengths (a) $V=0.1$, (b) $5$, and (c) $60$, respectively. (d-f) Corresponding atomic density imbalance $I(t)$. 
In the intermediate-interaction regime, the atomic density imbalance shows negligible initial-state dependence, while the photon correlation remains sub-Poissonian ($\overline{g}^{(2)}<1$) despite some initial-state dependence, consistent with thermalizing dynamics of the atomic subspace and nonthermal photon statistics.
By comparison, pronounced initial-state dependence persists in both sectors in the weak- and strong-interaction regimes. All calculations are performed for $L=16$.}

\label{fig:sm-initial-states}
\end{figure}
In this section, we examine the initial-state dependence of the many-body dynamics. A characteristic feature of thermalization is that different initial states with the same conserved quantities exhibit the same long-time values of local observables. We consider quenches from eight distinct atom-cavity product states. These include the $\mathbb{Z}_2$ atomic configuration with the cavity in vacuum, as considered in the main text, and additional states constructed by removing one or two Rydberg excitations from the checkerboard configuration and preparing the cavity in the corresponding one- or two-photon Fock state. All eight initial states have the same mean energy and total excitation number, so that their dynamics can be compared at fixed values of these quantities. 

As shown in Fig.~\ref{fig:sm-initial-states}, the initial-state dependence varies markedly across the three interaction regimes. At intermediate interaction $V=5$, the atomic density imbalance $I(t)$ rapidly relaxes toward zero, while the photon correlation approaches sub-Poissonian values, $\overline{g}^{(2)}<1$, for all eight initial states. This indicates that the coexistence of atomic thermalization and nonthermal photon statistics is robust against initial-state variations. %
For both weak ($V=0.1$) and strong ($V=60$)
interactions, the dynamics 
depends on the initial state, with strong temporal
fluctuations in the photon correlation and persistent
oscillations in the atomic imbalance.
These results highlight the contrasting dynamical behaviors of the atomic and photonic sectors in the intermediate-interaction regime.

\section*{S4. Photon correlations in the exact Tavis-Cummings model}
\phantomsection\label{sec:s4}
\begin{figure}[th]
\centering
\includegraphics[width=0.85\linewidth]{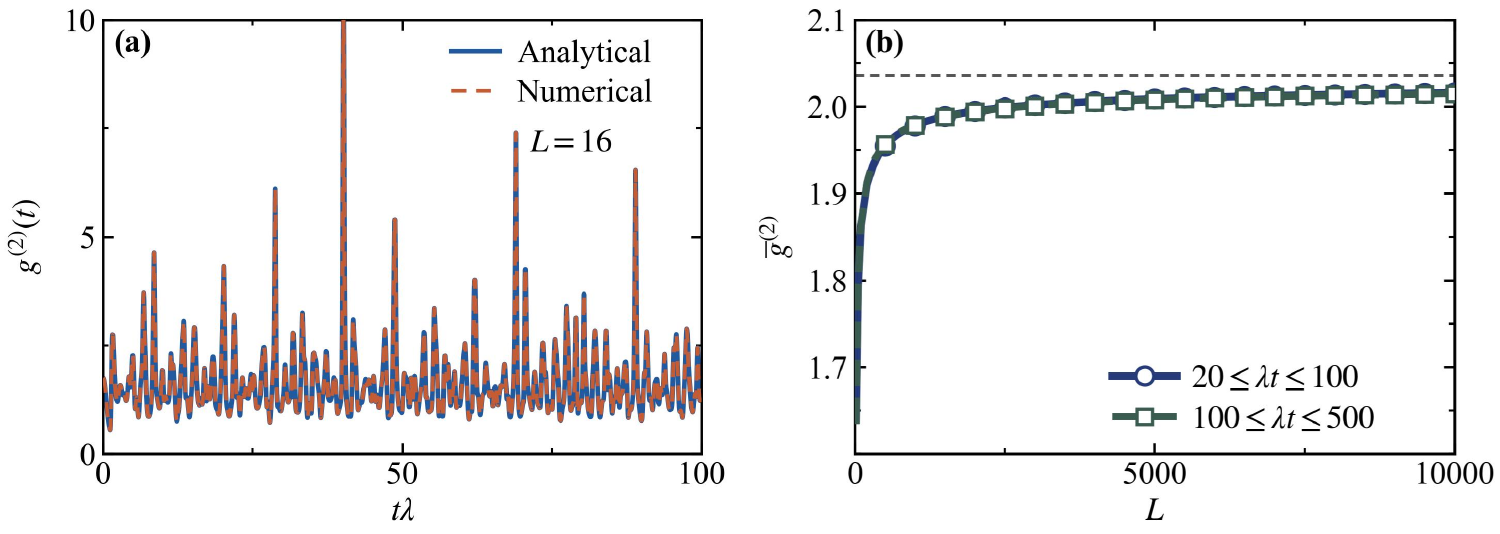}
\caption{ (a) Time evolution of the photon correlation $g^{(2)}(t)$ for the integrable Tavis-Cummings model with $L=16$, 
obtained from TDVP and analytical calculations. (b) Time-averaged photon correlation $\overline{g}^{(2)}$, calculated using Eq.~\eqref{eq:s1-tc-exact_g2}. The blue solid and green dashed curves correspond to time averages over $20\leq\lambda t\leq100$ and $100\leq\lambda t\leq500$, respectively. The horizontal dashed line indicates the thermodynamic-limit value  $\overline{g}^{(2)}\simeq2.0326$.}
\label{fig:s1-g2-scaling}
\end{figure}

In this section, we derive an exact expression for the photon second-order correlation function in the integrable Tavis-Cummings model and estimate its thermodynamic-limit behavior using a semiclassical approximation. For $V=0$, the Hamiltonian in Eq.~(1) of the main text reduces to the integrable Tavis-Cummings model~\cite{Tavis1968,Sauerwein2023Cavity,Baghdad2023Polaritons,PhysRevA.109.033716},
\begin{equation}
H_{\rm TC}=\lambda(aJ_++a^\dagger J_-),
\label{eq:s1-tc-ham}
\end{equation}
where $J_\pm=\sum_{i=1}^{L}\sigma_i^\pm$. For this model, both the total spin
$J^2$ and the total excitation number
\[
\mathcal N=a^\dagger a+J_z+\frac{L}{2},
\]
are conserved, where $J_z=\frac{1}{2}\sum_i\sigma_i^z$.
For a chain of $L=2M$ atoms, the initial state considered in the main text,
\[
|\psi(0)\rangle
=|\downarrow,\uparrow,\downarrow,\uparrow,\cdots\rangle
\otimes|0\rangle,
\]
has $\mathcal N=M$ and $J_z=0$, and is a superposition of
eigenstates of $J^2$ with different eigenvalues. Its atomic component can be decomposed into total-spin
sectors with $J=0,\ldots,M$. The corresponding sector weights are
\[
p_J=
\frac{
\binom{2M}{M-J}-\binom{2M}{M-J-1}
}{
\binom{2M}{M}
}.
\]
The photon-number distribution and second-order correlation
are then obtained by summing over all $J$ sectors,
\begin{equation}
\begin{aligned}
P_n(t)&=\sum_{J=n}^{M}
p_J\left|
e^{-iH_Jt}
\right|^2,\\
g^{(2)}(t)&=
\frac{\sum_n n(n-1)P_n(t)}
{\left[\sum_n nP_n(t)\right]^2}.
\end{aligned}
\label{eq:s1-tc-exact_g2}
\end{equation}
The analytical expression for $g^{(2)}(t)$ is in excellent agreement with the numerical results of TDVP, as shown in Fig.~\ref{fig:s1-g2-scaling}(a).

To obtain the thermodynamic-limit estimate, we use the large-$M$ asymptotic behavior of the sector weights, $p_J\simeq M^{-1/2}f(J/\sqrt M)$, where $f(x)=2xe^{-x^2}$.
For large $J$, the zero-scaled-energy orbit in the semiclassical description gives the photon-occupation
distribution $\rho(y)\propto[y(1-y^2)]^{-1/2}$, with $y=n/J$.
This yields
\begin{equation}
\begin{aligned}
\overline{\langle n\rangle}
&\simeq\frac{\sqrt{\pi}}{2}b_1\sqrt M, \,{\rm and }\
\overline{\langle n(n-1)\rangle}
&\simeq\frac{M}{3},
\end{aligned}
\end{equation}
where $b_1=4[\Gamma(3/4)/\Gamma(1/4)]^2$.
Assuming that relative temporal fluctuations vanish in the thermodynamic limit, we obtain the asymptotic second-order photon correlation from the ratio of the time-averaged photon-number observables,
\begin{equation}
\overline{g}^{(2)}
\sim\frac{4}{3\pi b_1^2}
=\frac{\Gamma(1/4)^4}
{12\pi\Gamma(3/4)^4}
\simeq2.03263,
\end{equation}
which is close to the thermal-light value $\overline{g}^{(2)}=2$. This asymptotic estimate is consistent with the system-size dependence shown in Fig.~\ref{fig:s1-g2-scaling}(b), where $\overline{g}^{(2)}$ approaches the predicted thermodynamic-limit value as the system size increases.

\section*{S5. Effective model in the Rydberg blockade regime}
\label{sec:s5}

Starting from Eq.~(1) of the main
text at zero atomic and cavity detuning
$\delta\omega_0=\delta\omega_c=0$,
we derive second-order effective Hamiltonians
within a Schrieffer-Wolff perturbative framework.
For this purpose, we decompose the Hilbert space
into sectors labeled by the number of adjacent
Rydberg-excitation pairs. The contrasting dynamics shown in Figs.~3(a) and 3(b)
motivate different sector
truncations for $V=5$ and $V=60$.
We therefore first derive a general effective Hamiltonian for an arbitrary sector cutoff $\mathcal M$, and then specify $\mathcal M$ for the two interaction strengths.

\subsection*{A. Model and perturbative approach}
\label{sm:(A)}
We consider an open chain of $L$ Rydberg atoms
coupled to a single cavity mode. The Hamiltonian in Eq.~(1) of the main text
is decomposed as
\begin{equation}
\begin{aligned}
H&=H_0+X,
\end{aligned}
\label{eq:s2-model}
\end{equation}
where $H_0 =VB$ and $X=\lambda\sum_{i=1}^{L} (a\sigma_i^++a^\dagger\sigma_i^-)$, with $B=\sum_{i=1}^{L-1}n_i n_{i+1}$.
The operator $B$ counts the number of adjacent Rydberg-excitation pairs. The eigenspace of $B$ with eigenvalue $m$ is denoted by $\mathcal H_m$. The projector onto $\mathcal H_m$, denoted by $P_m$, satisfies
\begin{equation}
BP_m=mP_m,
\end{equation}
and the coupling between different $m$-sectors is
described by
\begin{equation}
\mathcal X_{mm'}=P_mXP_{m'},
\label{eq:s4-sector-blocks}
\end{equation}
which connects sector $m'$ to sector $m$.
For a given cutoff $\mathcal M$, we explicitly retain the sectors with $m\leq\mathcal M$, while treating those with $m>\mathcal M$ perturbatively.
The projectors onto the retained and eliminated
subspaces are
\begin{equation}
\begin{aligned}
P&=\sum_{m=0}^{\mathcal M}P_m,\\
Q&=1-P=\sum_{q>\mathcal M}P_q.
\end{aligned}
\end{equation}
Within the Schrieffer-Wolff framework, the perturbation $X$ is decomposed into block-diagonal and
block-off-diagonal components with respect to the $P$-$Q$ decomposition:
\begin{equation}
\begin{aligned}
X&=X_{\mathrm d}+X_{\mathrm{od}},\\
X_{\mathrm d}&=PXP+QXQ,\\
X_{\mathrm{od}}&=PXQ+QXP.
\end{aligned}
\end{equation}
We then perform a unitary transformation to perturbatively eliminate the coupling between the retained and eliminated subspaces,
\begin{equation}
\widetilde H=e^SHe^{-S},
\end{equation}
where $S^\dagger=-S$. Choosing the generator $S$ to satisfy $[S,H_0]=-X_{\mathrm{od}}$, the transformed Hamiltonian up to second order is
\begin{equation}
\begin{aligned}
\widetilde H
={}&H_0+X_{\mathrm d}
+[S,X_{\mathrm d}]
+\frac12[S,X_{\mathrm{od}}]
+O(X^3/V^2).
\end{aligned}
\end{equation}
Since $[S,X_{\mathrm d}]$ is block-off-diagonal with respect to the $P$-$Q$ decomposition, projecting the transformed Hamiltonian onto the retained subspace gives
\begin{equation}
\begin{aligned}
H_{\mathrm{eff}}^{(\mathcal M)}
={}&PH_0P+PXP
+\frac12P[S,X_{\mathrm{od}}]P
+O(X^3/V^2).
\end{aligned}
\label{eq:s2-sw-effective}
\end{equation}

For an arbitrary sector cutoff $\mathcal M$, the leading-order Schrieffer-Wolff generator can be expressed in terms of the intersector couplings as
\begin{equation}
S=
\sum_{\substack{0\leq m\leq\mathcal M\\q>\mathcal M}}
\frac{\mathcal X_{qm}-\mathcal X_{mq}}
{(q-m)V}.
\label{eq:s4-general-generator}
\end{equation}
Substituting this expression into
Eq.~\eqref{eq:s2-sw-effective} yields
\begin{align}
H_{\mathrm{eff}}^{(\mathcal M)}
={}&V\sum_{m=0}^{\mathcal M}mP_m
+\sum_{m,m'=0}^{\mathcal M}\mathcal X_{mm'}
\label{eq:s4-general-effective}\\
&-\frac{1}{2V}
\sum_{\substack{0\leq m,m'\leq\mathcal M\\q>\mathcal M}}
\left(\frac{1}{q-m}+\frac{1}{q-m'}\right)
\mathcal X_{mq}\mathcal X_{qm'}.
\nonumber
\end{align}
Here, the first term gives the unperturbed interaction energy of each retained $m$-pair sector. The second term describes the first-order coupling within the retained subspace induced by the atom-cavity interaction. The third term accounts for second-order virtual transitions from the retained subspace through the eliminated high-energy sectors.
We remark here that, since a single atomic flip changes the number of adjacent Rydberg-excitation pairs by at most two, only the eliminated sectors with $q=\mathcal M+1$ and $q=\mathcal M+2$ can contribute to the second-order effective Hamiltonian. This restriction concerns the sectors entering the second-order processes, while the complementary projector remains exactly $Q=1-P$, including all sectors with $q>\mathcal M$.

\subsection*{B. Effective Hamiltonian in the moderate-interaction regime}
\label{sm:(B)}

For a moderate interaction strength $V=5$, the $m=0$ and $m=1$ sectors become dominant. We therefore retain both sectors by choosing
\begin{equation}
P=P_0+P_1.
\end{equation}
The virtual transitions of second-order effective Hamiltonian involve only the 
eliminated sectors 
with $m=2$ and $m=3$.
Accordingly,
the general generator in
Eq.~\eqref{eq:s4-general-generator}
reduces to
\begin{equation}
\begin{aligned}
S={}&
\frac{\mathcal X_{20}-\mathcal X_{02}}{2V}+\frac{\mathcal X_{21}-\mathcal X_{12}}{V}+\frac{\mathcal X_{31}-\mathcal X_{13}}{2V}.
\end{aligned}
\label{eq:s2-generator}
\end{equation}
The resulting effective Hamiltonian is
\begin{equation}
{
\begin{aligned}
H_{\mathrm{eff}}^{(\mathcal M=1)}
={}&VP_1
+\mathcal X_{00}
+\mathcal X_{01}
+\mathcal X_{10}
+\mathcal X_{11}\\
&-\frac{\mathcal X_{02}\mathcal X_{20}}{2V}-\frac{\mathcal X_{12}\mathcal X_{21}}{V}-\frac{\mathcal X_{13}\mathcal X_{31}}{2V}-\frac{3}{4V}
\left(
\mathcal X_{02}\mathcal X_{21}
+\mathcal X_{12}\mathcal X_{20}
\right).
\end{aligned}
}
\label{eq:s2-sym-denominators}
\end{equation}
Here, the first three second-order terms
describe virtual excursions
$0\to2\to0$, $1\to2\to1$, and
$1\to3\to1$, respectively.
The last term describes an effective
second-order coupling between the retained
$m=0$ and $m=1$ sectors mediated by the
eliminated $m=2$ sector.
Its coefficient is determined by the
symmetrized energy denominators,
\begin{equation}
\frac12\left(
\frac{1}{E_0-E_2}
+\frac{1}{E_1-E_2}
\right)
=-\frac{3}{4V}.
\end{equation}

To express Eq.~\eqref{eq:s2-sym-denominators}
in terms of local spin-photon operators,
we introduce $p_i=1-n_i$.
The effective Hamiltonian is written as
\begin{equation}
H_{\mathrm{eff}}^{(\mathcal M=1)}
=VP_1+H_{(1)}^{[1]}+H_{(1)}^{[2]},
\label{eq:s2-v5-final}
\end{equation}
where the first-order contribution is
\begin{equation}
\begin{aligned}
H_{(1)}^{[1]}
=\lambda\Bigg\{
a\sum_{i=1}^{L}\sigma_i^+
\Big[
&p_{i-1}p_{i+1}P+
(n_{i-1}p_{i+1}
+p_{i-1}n_{i+1})P_0
\Big]
+\mathrm{H.c.}
\Bigg\},
\end{aligned}
\label{eq:s4-v5-first}
\end{equation}
and the second-order correction reads
\begin{equation}
\begin{aligned}
H_{(1)}^{[2]}
={}&-\frac{\lambda^2a^\dagger a}{V}
\Bigg\{
P_1\sum_{i=1}^{L}p_i
\Big(
n_{i-1}p_{i+1}
+p_{i-1}n_{i+1}
\Big)P_1+\frac12P\sum_{i=1}^{L}
p_i n_{i-1}n_{i+1}P\\
&+
P_1\sum_{\substack{i,j=1\\i\ne j}}^{L}
\Big(
n_{i-1}p_{i+1}
+p_{i-1}n_{i+1}
\Big)
\sigma_i^-\sigma_j^+
\Big(
n_{j-1}p_{j+1}
+p_{j-1}n_{j+1}
\Big)P_1\\
&+\frac12P_1
\sum_{i=1}^{L-1}n_{i-1}n_{i+2}
\Big(
\sigma_i^+\sigma_{i+1}^-
+\sigma_i^-\sigma_{i+1}^+
\Big)P_1\\
&+\frac34\Bigg[
P_0\sum_{i=1}^{L-1}
\Big(
n_{i-1}\sigma_i^-\sigma_{i+1}^+
+n_{i+2}\sigma_i^+\sigma_{i+1}^-
\Big)P_1+\mathrm{H.c.}
\Bigg]
\Bigg\}.
\end{aligned}
\label{eq:s4-v5-second}
\end{equation}
Here, the second-order correction, which is proportional to the photon-number operator $a^\dagger a$, generates photon-number-dependent energy shifts and constrained spin-exchange processes. In addition, the $m=0$ and $m=1$ sectors remain dynamically coupled within the retained space.

\subsection*{C. Effective Hamiltonian in the strong-blockade regime}
\label{sm:(C)}
For sufficiently strong interactions, such as $V=60$, adjacent Rydberg-excitation pairs are energetically suppressed.
The dynamics can therefore be described by retaining only the $m=0$ sector, corresponding to
$P=P_0$. In this case, only the eliminated sectors
$m=1$ and $m=2$ contribute to the
second-order virtual processes, and
Eq.~\eqref{eq:s4-general-effective} reduces to
\begin{equation}
{
\begin{aligned}
H_{\mathrm{eff}}^{(\mathcal M=0)}
={}&\mathcal X_{00}
-\frac{\mathcal X_{01}\mathcal X_{10}}{V}-\frac{\mathcal X_{02}\mathcal X_{20}}{2V}.
\end{aligned}
}
\label{eq:s2-v60-compact}
\end{equation}
Expressed in terms of spin-photon
operators, the effective Hamiltonian~(\ref{eq:s2-v60-compact}) reads
\begin{equation}
\begin{aligned}
H_{\mathrm{eff}}^{(\mathcal M=0)}
={}&P_0\Bigg\{
\lambda\sum_{i=1}^{L}
p_{i-1}
(a\sigma_i^+
+a^\dagger\sigma_i^-)
p_{i+1}-\frac{\lambda^2a^\dagger a}{V}
\Bigg[
\sum_{i=1}^{L}p_i
\Big(
n_{i-1}p_{i+1}
+p_{i-1}n_{i+1}
+\frac12n_{i-1}n_{i+1}
\Big)\\
&+
\sum_{i=1}^{L-1}
p_{i-1}
\Big(
\sigma_i^+\sigma_{i+1}^-
+\sigma_i^-\sigma_{i+1}^+
\Big)p_{i+2}
\Bigg]
\Bigg\}P_0.
\end{aligned}
\label{eq:s2-v60-local}
\end{equation}
In the $V\to\infty$ limit, the second-order corrections vanish, and the effective Hamiltonian~(\ref{eq:s2-v60-local}) 
reduces to the cavity-assisted PXP model introduced in Eq.~(3) of the main text,
\begin{equation}
\begin{aligned}
H_{\rm CPXP}=&\sum_i\lambda\left(ap_{i-1}\sigma_i^+p_{i+1}+
{\rm H.c.}
\right).
\end{aligned}
\label{eq:s4-cpxp}
\end{equation}

\begin{figure}[t!]
\centering
\includegraphics[width=0.97\linewidth]{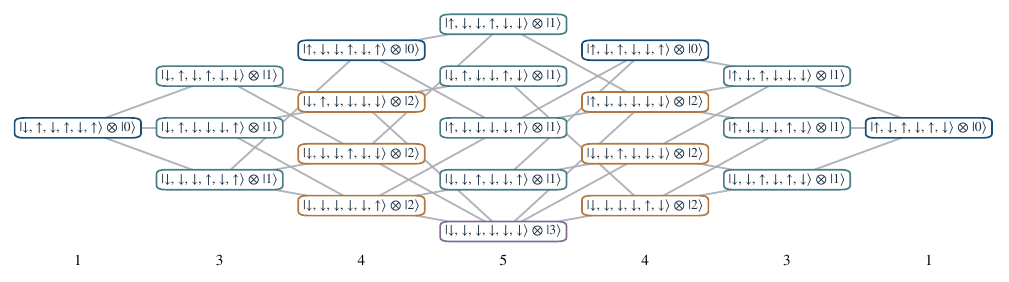}
\caption{\label{fig:s3-cpxp-fsa-graph}Configuration graph in the constrained Hilbert space for $L=6$. Each vertex represents a basis state $|s_1\ldots s_6\rangle \otimes |n\rangle$, where $s_i$ and $n$ denote the atomic spin and photon number, respectively. 
The two opposite N\'eel configurations occupy the first and
last layers.
}
\end{figure}

We now examine how Rydberg blockade and excitation-number conservation jointly constrain the many-body dynamics of the coupled atom-cavity system in the strong-interaction regime. 
Within the resulting constrained Hilbert space, the allowed spin flips define a configuration graph. For the illustrative chain with $L=6$ and initial state
$|\psi(0)\rangle = \left|\downarrow,\uparrow,\downarrow,\uparrow,\downarrow,\uparrow\right\rangle\otimes|0\rangle$,
the graph consists of 21 vertices and 38 edges, as shown in Fig.~\ref{fig:s3-cpxp-fsa-graph}.
The shortest-path distance $\ell$ from the initial state partitions the graph into seven layers, containing $1,3,4,5,4,3$, and $1$ states, respectively.

The layered structure provides a natural basis for constructing the forward-scattering states. Let $\Pi_\ell$ denote the projector onto the subspace spanned by the configurations in the $\ell$-th layer. The forward-scattering operator and the corresponding normalized states are defined as
\begin{equation}
T_+=\frac1\lambda\sum_{\ell=0}^{5}\Pi_{\ell+1}H_{\rm CPXP}\Pi_\ell,
\quad
|\psi_\ell\rangle=\frac{T_+^\ell|\psi(0)\rangle}{\sqrt{N_\ell}},
\label{eq:s3-cpxp-fsa-definition}
\end{equation}
where $N_\ell=\|T_+^\ell|\psi(0)\rangle\|^2$. For this $L=6$ chain, the resulting forward-scattering states are

{\small
\allowdisplaybreaks[2]
\begin{align*}
|\psi_1\rangle={}&\frac{1}{\sqrt3}\bigl[|\downarrow,\downarrow,\downarrow,\uparrow,\downarrow,\uparrow\rangle\otimes|1\rangle+|\downarrow,\uparrow,\downarrow,\downarrow,\downarrow,\uparrow\rangle\otimes|1\rangle+|\downarrow,\uparrow,\downarrow,\uparrow,\downarrow,\downarrow\rangle\otimes|1\rangle\bigr],\\[-1pt]
|\psi_2\rangle={}&\frac{1}{5}\bigl[|\uparrow,\downarrow,\downarrow,\uparrow,\downarrow,\uparrow\rangle\otimes|0\rangle+2\sqrt2|\downarrow,\downarrow,\downarrow,\downarrow,\downarrow,\uparrow\rangle\otimes|2\rangle+2\sqrt2|\downarrow,\downarrow,\downarrow,\uparrow,\downarrow,\downarrow\rangle\otimes|2\rangle+2\sqrt2|\downarrow,\uparrow,\downarrow,\downarrow,\downarrow,\downarrow\rangle\otimes|2\rangle\bigr],\\[-1pt]
|\psi_3\rangle={}&\frac{1}{\sqrt{298}}\bigl[6\sqrt6|\downarrow,\downarrow,\downarrow,\downarrow,\downarrow,\downarrow\rangle\otimes|3\rangle+4|\downarrow,\downarrow,\uparrow,\downarrow,\downarrow,\uparrow\rangle\otimes|1\rangle\\
&\qquad+4|\downarrow,\uparrow,\downarrow,\downarrow,\uparrow,\downarrow\rangle\otimes|1\rangle+5|\uparrow,\downarrow,\downarrow,\downarrow,\downarrow,\uparrow\rangle\otimes|1\rangle+5|\uparrow,\downarrow,\downarrow,\uparrow,\downarrow,\downarrow\rangle\otimes|1\rangle\bigr],\\[-1pt]
|\psi_4\rangle={}&\frac{1}{\sqrt{3585}}\bigl[9|\uparrow,\downarrow,\uparrow,\downarrow,\downarrow,\uparrow\rangle\otimes|0\rangle+22\sqrt2|\downarrow,\downarrow,\downarrow,\downarrow,\uparrow,\downarrow\rangle\otimes|2\rangle+22\sqrt2|\downarrow,\downarrow,\uparrow,\downarrow,\downarrow,\downarrow\rangle\otimes|2\rangle+28\sqrt2|\uparrow,\downarrow,\downarrow,\downarrow,\downarrow,\downarrow\rangle\otimes|2\rangle\bigr],\\[-1pt]
|\psi_5\rangle={}&\frac{1}{\sqrt{29625}}\bigl[88|\downarrow,\downarrow,\uparrow,\downarrow,\uparrow,\downarrow\rangle\otimes|1\rangle+100|\uparrow,\downarrow,\downarrow,\downarrow,\uparrow,\downarrow\rangle\otimes|1\rangle+109|\uparrow,\downarrow,\uparrow,\downarrow,\downarrow,\downarrow\rangle\otimes|1\rangle\bigr],\\[-1pt]
|\psi_6\rangle={}&|\uparrow,\downarrow,\uparrow,\downarrow,\uparrow,\downarrow\rangle\otimes|0\rangle.
\end{align*}}
The corresponding normalization factors are
\begin{equation}
(N_0,\ldots,N_6)=(1,3,25,298,3585,29625,297^2).
\end{equation}
These states satisfy
\begin{equation}
\Pi_{\ell+1}H_{\rm CPXP}|\psi_\ell\rangle
=\lambda\sqrt{\frac{N_{\ell+1}}{N_\ell}}\,
|\psi_{\ell+1}\rangle,
\end{equation}
for $\ell=0,\ldots,5$.
Note that reverse scattering can generate components orthogonal to $|\psi_{\ell-1}\rangle$, indicating that the
seven-layer states form an approximate forward-scattering ladder rather than an exactly invariant subspace.

\section*{S6. Experimental realization and detection}
\phantomsection\label{sec:s6}
The proposed model can be implemented using a one-dimensional array of optically trapped $^{87}\mathrm{Rb}$ atoms coupled to a high-finesse optical cavity~\cite{jgdt-d61y,Xiang2026RydbergCavity,Chen2022BowTie}. The effective two-level system comprises the $5S_{1/2}$ ground state $\left|\downarrow\right\rangle$ and the $60S_{1/2}$ Rydberg state $\left|\uparrow\right\rangle$, coupled via the off-resonant intermediate state (e.g. $5P$  or $6P$) by the cavity field and a classical coupling laser. Adiabatic elimination of the intermediate state yields an effective atom-cavity coupling $\lambda\equiv g_0\Omega/\Delta$, where $g_0$, $\Omega$, and $\Delta$ are the single-atom cavity coupling, classical Rabi frequency, and intermediate-state detuning, respectively.
In these experiments, $g_0/2\pi$ is typically in the range of $1$--$30\,\mathrm{MHz}$~\cite{picot2026}. For an off-resonant drive with $\Omega/\Delta\sim0.05$--$0.1$, the resulting effective coupling can reach $\lambda/2\pi\sim50$--$3000\,\mathrm{kHz}$.
As a representative parameter choice of $\lambda/2\pi=3\,\mathrm{MHz}$, together with a cavity photon
loss rate of $\kappa/2\pi\simeq110\,\mathrm{kHz}$~\cite{jgdt-d61y}, we obtain $\kappa/\lambda\simeq0.037$, placing the system in the strong-coupling regime. For the $60S_{1/2}$ Rydberg state, the van der Waals coefficient is $|C_6|/h\simeq135\,\mathrm{GHz}\,\mu\mathrm{m}^6$. The nearest-neighbor interaction strength $V$ can be tuned by varying the interatomic spacing, allowing access to the interaction regimes considered in this work. 

The initial staggered $\mathbb Z_2$ state can be prepared by combining global Rydberg excitation with site-selective addressing, with the cavity initially in vacuum. Following initialization, the atom-cavity dynamics are activated by tuning the two-photon resonance. 
Site-resolved measurements of Rydberg populations and Hanbury Brown--Twiss measurements of the cavity output provide access to the atomic imbalance and the second-order photon correlation function $g^{(2)}(t)$, respectively. These measurements enable experimental tests of the coexistence of atomic thermalization and nonclassical photon statistics. 
The characteristic timescale for observing this coexistence is
$t\sim30/\lambda$ in our simulations. This timescale is shorter than the effective lifetime of the $60S_{1/2}$ Rydberg state of $^{87}\mathrm{Rb}$ at room temperature. The observation of these dynamics could be further facilitated by suppressing black-body-radiation-induced transitions through cryogenic operation.

\end{document}